\documentclass[10pt,journal,letterpaper]{IEEEtran}
\usepackage[T1]{fontenc}
\usepackage{graphicx}
\usepackage{xcolor}
\usepackage{amsmath,amssymb,amsthm,bm,booktabs,cite,pgfplots,balance}
\usepgfplotslibrary{groupplots,fillbetween}
\usetikzlibrary{arrows.meta}
\pgfplotsset{compat=1.18}
\usepackage[hidelinks]{hyperref}
\newcommand{\E}{\mathbb E}

\newcommand{\diag}{\operatorname{diag}}
\newcommand{\T}{\mathsf T}
\definecolor{qam}{RGB}{0,91,150}
\definecolor{apsk}{RGB}{190,77,20}
\definecolor{blind}{RGB}{55,125,73}
\pgfplotsset{letteraxis/.style={width=3.1in,height=1.85in,
 tick label style={font=\footnotesize},label style={font=\footnotesize},
 legend style={font=\footnotesize,draw=none,fill=white},
 grid=major,grid style={gray!18},line width=.7pt,mark size=1.6pt}}
\makeatletter
\renewcommand{\@IEEEfigurecaptionsepspace}{\vskip 2pt\relax}
\makeatother
\begin{document}
\title{Probabilistic Constellation Shaping for Cooperative Multi-Cell Sensing-Assisted Communications}
\author{Jiaming Hu, Kaitao Meng, \IEEEmembership{Senior Member, IEEE}, and
Christos Masouros, \IEEEmembership{Fellow, IEEE}}
\maketitle

\begingroup
\renewcommand{\thefootnote}{}
\footnotetext{J. Hu and C. Masouros are with the Department of Electronic and Electrical Engineering, University College London, London, United Kingdom (e-mails: \{jiaming.hu.19, c.masouros\}@ucl.ac.uk).}
\footnotetext{K. Meng is with the Department of Electrical and Electronic Engineering, University of Manchester, Manchester, United Kingdom (e-mail: kaitao.meng@manchester.ac.uk).}
\endgroup

\begin{abstract}
Accurate beam alignment and vehicle localisation are essential for sensing-assisted vehicular communications. We propose a cooperative beam tracking framework in which two base stations (BSs) use the communication-data payload to track a vehicle. By jointly processing monostatic and bistatic range-Doppler observations from spatially separated BSs, the framework exploits complementary geometric information to track the vehicle's position and velocity. These estimates enable transmit and receive beam prediction with reduced reliance on high-resolution angular measurements. We analytically link the data signal's constellation probabilities to prediction error via the inverse second moment and derive a closed-form probabilistic constellation shaping (PCS) design that minimises local prediction error under a fixed-trajectory covariance model. Furthermore, we optimise the symbol probabilities to maximise conditional communication mutual information (MI), accounting for beam prediction errors at both ends of the downlink. Under the evaluated conditions, cooperative tracking achieves lower beam prediction root mean squared error (RMSE) than the single-BS baselines and shorter measured processing times at the two BSs than the tested single-BS implementations. For both 64-QAM- and 64-APSK-based PCS, the highest sampled MI occurs at an inverse second moment above the tracking-optimal value.
\end{abstract}

\section{Introduction}
Connected and automated vehicles rely on highly reliable communication and precise localisation to ensure safe, coordinated driving~\cite{FanKalman}. Integrated sensing and communication (ISAC) unifies these functions via shared waveforms for simultaneous data transmission and target tracking~\cite{liuISACOverview,FanKalman}, positioning the vehicle as both a communication user and a sensing target. While millimetre-wave (mmWave) links offer abundant bandwidth, their severe propagation loss necessitates highly directional narrow beams. High vehicle mobility rapidly disrupts this alignment, making continuous beam tracking critical. To mitigate the heavy overhead of repeated pilot-based training, sensing-assisted approaches proactively exploit radar echoes to predict transmit and receive beam directions~\cite{FanKalman}. Beyond traditional beamforming and resource allocation, constellation design provides an additional degree of freedom to manage the communication-sensing trade-off. PCS achieves this by adjusting symbol probabilities while keeping constellation coordinates fixed, a flexibility widely exploited to balance data rates against ambiguity function (AF) quality~\cite{10685511}, sensing channel estimation errors~\cite{11391499}, and other waveform criteria~\cite{zhang2024input,yang2026fullframe}. In sensing-assisted beam tracking, the constellation probabilities determine the inverse second moment of the transmitted symbols, to which the filtered-noise variance under reciprocal filtering is proportional~\cite{han2025constellationdesignofdmISACdata,11535018}. This affects the accuracy of the range and Doppler estimates used to estimate the vehicle state. Errors in the estimated state can then cause misalignment of the predicted transmit and receive beams, reducing the beamforming gains and the communication signal-to-noise ratio (SNR). Constellation probabilities therefore influence communication performance in two ways: through the mutual information achievable at a given SNR and through the beamforming gains determined by tracking accuracy. This relationship has also been studied for single-base station (BS) predictive beamforming~\cite{huSingle}.

The single-BS frameworks in~\cite{FanKalman,huSingle} use direct angular measurements for vehicle tracking. Their angular-estimation accuracy depends on the receive aperture, sensing signal-to-noise ratio (SNR), and observation geometry. Larger arrays can improve angular estimation but increase hardware and spatial-processing costs, while residual angular uncertainty can degrade localisation and beam prediction. These drawbacks motivate exploiting spatially distributed range-Doppler observations to track vehicle kinematics without requiring direct angular measurements~\cite{p5_cohenlevanon}. While cooperative sensing~\cite{p5_mengcoop} and distributed predictive beamforming~\cite{akcaliDistributed} exploit spatial diversity, the joint impact of constellation shaping and multi-BS cooperation on sensing-assisted communications remains unexplored. To address this gap, this letter develops a multi-BS cooperative vehicle beam tracking framework with PCS and optimises the constellation probabilities by accounting for their effects on both beam prediction accuracy and communication rate. By fusing monostatic and bistatic range–Doppler observations, the vehicle state is accurately updated without costly AoA estimation and both BS transmit and vehicle receive beams are further predicted. Within this framework, we analytically characterise how constellation probabilities govern beam prediction error and maximise communication mutual information (MI), jointly accounting for the input symbol distribution and the realised tracking-dependent array gains at both ends of the link.

Our main contributions are:
\begin{itemize}
\item We propose a multi-BS cooperative vehicle beam tracking framework based on range-Doppler estimation to achieve transmit and receive beam prediction without direct angular measurements.
\item We relate probabilistic constellation design to local prediction error and derive a closed-form tracking-optimal PCS design under a fixed-trajectory covariance model.
\item We compare the cooperative and single-BS tracking framework in terms of beam prediction RMSE and the processing time, proving the robustness of the proposed cooperative tracking framework.
\item We maximise the communication MI over the symbol PMF at each prescribed inverse second moment for fixed $64$-QAM and $64$-APSK codebooks, revealing the optimal constellations in our cooperative tracking framework.
\end{itemize}

\section{System Model}
\label{sec:system_model}
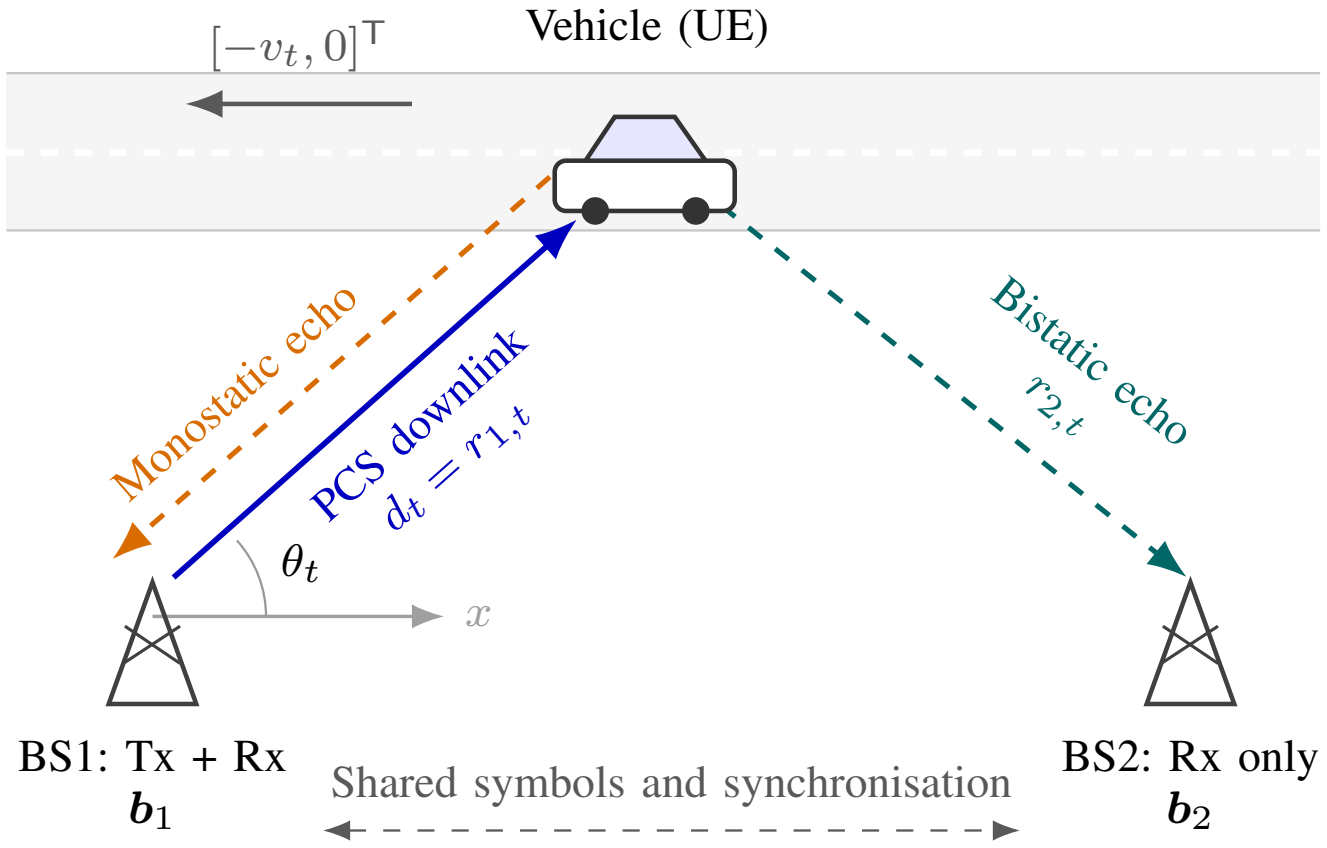
\begin{figure}[t]
\centering
\resizebox{\columnwidth}{!}{%
\begin{tikzpicture}[x=1cm,y=1cm,>=Latex,font=\footnotesize]
 \fill[gray!8] (-0.25,3.05) rectangle (7.85,4.02);
 \draw[gray!45] (-0.25,3.05)--(7.85,3.05);
 \draw[gray!45] (-0.25,4.02)--(7.85,4.02);
 \draw[white,dashed,line width=1.2pt] (-0.25,3.53)--(7.85,3.53);
 \draw[->,gray!75,line width=.6pt] (0.65,.67)--(2.45,.67) node[right] {$x$};
 \draw[->,blue!75!black,line width=1pt] (.78,.91)--(3.27,3.12)
  node[pos=.53,sloped,below=3pt,align=center,inner sep=2pt] {PCS downlink\\$d_t=r_{1,t}$};
 \draw[->,orange!85!black,dashed,line width=.9pt] (3.10,3.38)--(.40,1.02)
  node[pos=.65,sloped,above=3pt,inner sep=2pt] {Monostatic echo};
 \draw[->,teal!80!black,dashed,line width=.9pt] (4.16,3.20)--(7.03,.91)
  node[pos=.65,sloped,above=3pt,align=center,inner sep=2pt] {Bistatic echo\\$r_{2,t}$};
 \draw[gray!80] (1.35,.67) arc[start angle=0,end angle=42,radius=.70];
 \node at (1.57,1.00) {$\theta_t$};
 \draw[black!75,line width=.8pt] (.38,.13)--(.92,.13)--(.65,.88)--cycle;
 \draw[black!75,line width=.55pt] (.47,.38)--(.82,.61) (.48,.61)--(.82,.38);
 \draw[black!75,line width=.8pt] (6.78,.13)--(7.32,.13)--(7.05,.88)--cycle;
 \draw[black!75,line width=.55pt] (6.87,.38)--(7.22,.61) (6.88,.61)--(7.22,.38);
 \filldraw[draw=black!80,fill=white,line width=.8pt,rounded corners=2pt] (3.13,3.17) rectangle (4.24,3.48);
 \draw[draw=black!80,fill=blue!10,line width=.8pt] (3.32,3.48)--(3.50,3.75)--(3.87,3.75)--(4.06,3.48)--cycle;
 \fill[black!80] (3.38,3.17) circle (.085);
 \fill[black!80] (4.00,3.17) circle (.085);
 \node[above] at (3.70,4.05) {Vehicle (UE)};
 \draw[->,black!65,line width=.8pt] (2.25,3.83)--(.85,3.83)
  node[midway,above=2pt] {$[-v_t,0]^\T$};
 \node[below,align=center] at (.65,.03) {BS1: Tx + Rx\\$\bm b_1$};
 \node[below,align=center] at (7.05,.03) {BS2: Rx only\\$\bm b_2$};
 \draw[<->,black!65,dashed] (1.70,-.65)--(6.00,-.65)
  node[midway,above=2pt,inner sep=2pt] {Shared symbols and synchronisation};
\end{tikzpicture}%
}
\caption{Cooperative vehicle beam tracking. BS1 transmits the downlink signal and receives the monostatic echo, BS2 receives the bistatic echo. The two BSs share the transmitted symbols and synchronisation information.}
\label{fig:scenario}
\end{figure}

\subsection{Cooperative Tracking Framework}
We consider the cooperative vehicular communication system shown in Fig.~\ref{fig:scenario}. BS1 transmits an Orthogonal frequency-division multiplexing (OFDM) downlink signal to the vehicle and receives the monostatic echo, while BS2 receives the bistatic echo. The vehicle serves as both a communication user and a sensing target, requiring beam alignment for reliable communication and localisation for automated driving~\cite{FanKalman}. BS1 has $N_t$ transmit elements, each BS has $N_r$ receive elements, and the vehicle user equipment (UE) has $N_u$ receive elements.  All transmit and receive arrays are parallel uniform linear arrays (ULAs) with half-wavelength element spacing and axes aligned with the $x$-axis. BS2 obtains the transmit symbols and scheduling information through a calibrated, synchronised inter-BS backhaul link.

Let $i\in\{1,2\}$ index the BSs and $\bm b_i\in\mathbb R^2$ denote their antenna positions in the two-dimensional plane. The discrete index $t$ indicates sensing and communication time instants. To simplify the analysis, we consider planar vehicle motion along a road parallel to the $x$-axis. The velocity $v_t$ is defined to be positive for motion in the negative $x$-direction. The vehicle state comprises its azimuth, range, velocity and normalised complex channel coefficient:
\begin{equation}
 \bm x_t=[\theta_t,d_t,v_t,a_t]^\T,
 \label{eq:state}
\end{equation}
where $\theta_t$ is the azimuth measured from the positive $x$-axis, $d_t$ is the BS1-vehicle distance, and $a_t\in\mathbb C$ is the normalised complex channel coefficient of the BS1-vehicle channel. The vehicle position and velocity are
\begin{equation}
 \begin{aligned}
 \bm q_t&=\bm b_1+d_t[\cos\theta_t,\sin\theta_t]^\T,\\
 \dot{\bm q}_t&=[-v_t,0]^\T.
 \end{aligned}
 \label{eq:state_geometry}
\end{equation}
The distances and range rates relative to the two BSs are
\begin{equation}
 \begin{aligned}
 r_{i,t}&=\|\bm q_t-\bm b_i\|,\qquad r_{1,t}=d_t,\\
 u_{i,t}&=\dot r_{i,t}=\bm g_{i,t}^\T\dot{\bm q}_t,\qquad
 \bm g_{i,t}=\frac{\bm q_t-\bm b_i}{r_{i,t}},
 \end{aligned}
 \label{eq:planar_geometry}
\end{equation}
where $\bm g_{i,t}$ is the line-of-sight unit vector from BS $i$ to the vehicle. The range rate is the velocity projection $u_{i,t}=-v_t[\bm g_{i,t}]_1$, giving $u_{1,t}=-v_t\cos\theta_t$. The transmit-array direction cosine is $\xi_t=\cos\theta_t$.

Before each transmission, BS1 predicts the vehicle azimuth from the latest available state estimate and steers its beam accordingly. Echoes are processed coherently over each sensing time slot to update the state estimate for subsequent predictions. The UE uses the state information conveyed in the preceding frame, as specified in Section~\ref{sec:communication_model}.

\subsection{Sensing Signal Model}\label{sec:sensing_model}
For a half-wavelength ULA, define the unit-norm array response by $[\bm a_N(\theta)]_j=N^{-1/2}e^{-\mathrm{j}\pi(j-(N-1)/2)\cos\theta}$, $j=0,\ldots,N-1$, with the array centre as phase reference. Let $\widetilde\theta_{t|t-1}$ denote the azimuth predicted for instant $t$ from the state estimate at instant $t-1$. BS1 employs a transmit beamformer $\bm w_t=\bm a_{N_t}(\widetilde\theta_{t|t-1})$. The receive array response at BS $i$ is $\bm a^{\rm s}_{i,t}=\bm a_{N_r}(\theta_{i,t})$, where $\theta_{i,t}=\operatorname{atan2}(q_{y,t}-b_{y,i},q_{x,t}-b_{x,i})$ and $\theta_{1,t}=\theta_t$. The following sensing model assumes perfect receive beam alignment at the BSs, with $\bm w^{\rm s}_{R,i,t}=\bm a^{\rm s}_{i,t}$.

For a sensing block centred at instant $t$, let $m=0,\ldots,N_{\rm sc}-1$ and $k=0,\ldots,N_{\rm sym}-1$ index the subcarriers and OFDM symbols. Let $X_{t,m,k}\in\mathcal S=\{s_\ell\}_{\ell=1}^M$, with $s_\ell\ne0$ and $\E[|X_{t,m,k}|^2]=1$. For average symbol energy $E_s$, the transmit vector is
\begin{equation}
 \bm s_{t,m,k}=\sqrt{E_s}\,\bm w_t X_{t,m,k},\qquad \|\bm w_t\|=1.
 \label{eq:transmit}
\end{equation}
The monostatic and bistatic propagation distances are $2r_{1,t}$ and $r_{1,t}+r_{2,t}$, respectively. With propagation speed $c$ and wavelength $\lambda$, the corresponding delays and Doppler shifts are
\begin{equation}
 \begin{aligned}
 \tau_{1,t}&=2r_{1,t}/c,& f_{D,1,t}&=-2u_{1,t}/\lambda,\\
 \tau_{2,t}&=(r_{1,t}+r_{2,t})/c,&
 f_{D,2,t}&=-(u_{1,t}+u_{2,t})/\lambda.
 \end{aligned}
 \label{eq:physical_paths}
\end{equation}
Positive Doppler denotes decreasing path length. Assuming a common scattering coefficient for both sensing paths, the normalised echo coefficients are modelled as~\cite{huSingle}
\begin{equation}
 \beta_{i,t}=\frac{a_t^2d_t}{r_{i,t}},\qquad \beta_{1,t}=a_t^2.
 \label{eq:channel}
\end{equation}
\begingroup
\setlength{\abovedisplayskip}{4pt plus 1pt minus 1pt}
\setlength{\belowdisplayskip}{4pt plus 1pt minus 1pt}
\setlength{\belowdisplayshortskip}{4pt plus 1pt minus 1pt}
This model gives echo power proportional to $r_{1,t}^{-2}r_{i,t}^{-2}$. Define $f_m=(m-(N_{\rm sc}-1)/2)\Delta f$ as the $m$-th subcarrier frequency and $t_k=(k-(N_{\rm sym}-1)/2)T_s$ as the sampling time of the $k$-th OFDM symbol, where $\Delta f$ is the subcarrier spacing and $T_s$ is the OFDM-symbol duration. Let $\zeta=E_sN_tN_rG_{\rm s}$, where $G_{\rm s}$ is the reference scattering power gain, common to both sensing paths. The coefficients $\beta_{i,t}$ exclude the array and scattering power gains in $\zeta$. With $\bm n^{\rm s}_{i,t,m,k}\sim\mathcal{CN}(\bm0,\sigma_w^2\bm I_{N_r})$ and $\psi_{i,t,m,k}=-2\pi f_m\tau_{i,t}+2\pi t_kf_{D,i,t}$, the received signal vector is
\begin{equation}
 \begin{aligned}
 \bm y^{\rm s}_{i,t,m,k}={}&\sqrt{\zeta}\,\beta_{i,t}\bm a^{\rm s}_{i,t}
 \bm a_{N_t}^{\mathrm H}(\theta_t)\bm w_t\\
 &\times X_{t,m,k}e^{\mathrm{j}\psi_{i,t,m,k}}+\bm n^{\rm s}_{i,t,m,k}.
 \end{aligned}
\end{equation}
Applying the receive beamforming vector $\bm w^{\rm s}_{R,i,t}$ to the received signal vector yields the scalar observation $Y_{i,t,m,k}=(\bm w^{\rm s}_{R,i,t})^{\mathrm H}\bm y^{\rm s}_{i,t,m,k}$:
\begin{equation}
 Y_{i,t,m,k}=\sqrt{\zeta}\,\beta_{i,t}\delta_t X_{t,m,k}
 e^{\mathrm{j}\psi_{i,t,m,k}}+W_{i,t,m,k},
 \label{eq:grid}
\end{equation}
where $\delta_t=\bm a_{N_t}^{\mathrm H}(\theta_t)\bm w_t$ is the transmit beamforming response and $W_{i,t,m,k}=(\bm w^{\rm s}_{R,i,t})^{\mathrm H}\bm n^{\rm s}_{i,t,m,k}$ is the noise term after receive beamforming. Note that under the assumed receive beam alignment, $(\bm w^{\rm s}_{R,i,t})^{\mathrm H}\bm a^{\rm s}_{i,t}=1$. Since $\|\bm w^{\rm s}_{R,i,t}\|=1$, the noise satisfies $W_{i,t,m,k}\sim\mathcal{CN}(0,\sigma_w^2)$.

Both sensing paths share the BS1 transmit beam and its pointing error $\Delta\theta_t=\theta_t-\widetilde\theta_{t|t-1}$. Defining $e_{\xi,t}=\cos\theta_t-\cos\widetilde\theta_{t|t-1}$, the transmit beamforming response and normalised power gain are
\begin{equation}
 \begin{aligned}
 \delta_t&=\frac1{N_t}\sum_{j=0}^{N_t-1}
 e^{\mathrm{j}\pi(j-(N_t-1)/2)e_{\xi,t}},\\
 B_{N_t}(e_{\xi,t})&=|\delta_t|^2
 =\frac1{N_t^2}\left|\sum_{j=0}^{N_t-1}e^{\mathrm{j}\pi j e_{\xi,t}}\right|^2.
 \end{aligned}
 \label{eq:beam_gain}
\end{equation}
The function $B_N$ is the normalised power gain of an $N$-element ULA. We assume a single vehicle target, zero self-interference, and perfect compensation of timing and frequency offsets as well as intercarrier interference.

\subsection{Communication Signal Model}
\label{sec:communication_model}
At time slot $t$, BS1 predicts the vehicle azimuth $\theta_t$ using the state estimate at $t-1$, yielding $\widetilde\theta_{t|t-1}$. The UE uses $\widetilde\theta_{t|t-2}$, which was computed from the state estimate at $t-2$ and conveyed to the UE in the preceding frame. Thus, both beams target the vehicle at time slot $t$, but the UE prediction is based on older state information. The transmit and receive beamforming vectors are $\bm w_{T,t}=\bm a_{N_t}(\widetilde\theta_{t|t-1})$ and $\bm w_{R,t}=\bm a_{N_u}(\widetilde\theta_{t|t-2})$, respectively, with $\bm w_{T,t}=\bm w_t$.

Let $\delta_{T,t}=\delta_t$ and $\delta_{R,t}=\bm w_{R,t}^{\mathrm H}\bm a_{N_u}(\theta_t)$ denote the transmit and receive beamforming responses. Set $h^{\rm c}_t=a_t$ and let $h^{\rm c}_{t,0}$ be its value on the common noise-free reference trajectory. After receive combining and ideal delay-Doppler compensation, the signal normalised by $h^{\rm c}_{t,0}$ can be expressed as
\begin{equation*}
 y^{\rm c}_t=\sqrt{E_s}\,\frac{h^{\rm c}_t}{h^{\rm c}_{t,0}}
 \delta_{R,t}\delta_{T,t}X_t+w^{\rm c}_t.
\end{equation*}
where $X_t$ is a data symbol satisfying $\E[|X_t|^2]=1$, and $w^{\rm c}_t\sim\mathcal{CN}(0,N_0)$ denotes the receiver noise after division by $h^{\rm c}_{t,0}$.
The transmit and receive angular errors are $\Delta\theta_{T,t}=\theta_t-\widetilde\theta_{t|t-1}$ and $\Delta\theta_{R,t}=\theta_t-\widetilde\theta_{t|t-2}$. Here, $\Delta\theta_{T,t}=\Delta\theta_t$ and $e_{T,t}=e_{\xi,t}$. The direction-cosine errors $e_{T,t}$ and $e_{R,t}$ determine the power gains $G_{T,t}=|\delta_{T,t}|^2$ and $G_{R,t}=|\delta_{R,t}|^2$ through
\begin{equation}
 \begin{alignedat}{2}
 e_{T,t}&=\cos\theta_t-\cos\widetilde\theta_{t|t-1},&\quad G_{T,t}&=B_{N_t}(e_{T,t}),\\
 e_{R,t}&=\cos\theta_t-\cos\widetilde\theta_{t|t-2},&\quad G_{R,t}&=B_{N_u}(e_{R,t}).
 \end{alignedat}
 \label{eq:communication_beams}
\end{equation}
With nominal aligned reference SNR $\gamma_{\mathrm{c},0}=E_s/N_0$, the realised communication SNR is
\begin{equation}
 \gamma_{\mathrm{c},t}=\gamma_{\mathrm{c,al},t}G_{T,t}G_{R,t},\qquad
 \gamma_{\mathrm{c,al},t}=\gamma_{\mathrm{c},0}\frac{|h^{\mathrm{c}}_t|^2}{|h^{\mathrm{c}}_{t,0}|^2}.
 \label{eq:communication_snr}
\end{equation}
Assuming perfect knowledge of the effective channel at the UE, the received signal is phase-compensated and normalised to unit noise variance, yielding the equivalent channel $Y=\sqrt{\Gamma^{\mathrm c}}X+Z$, where $\Gamma^{\mathrm c}$ denotes the received SNR random variable with realisation $\gamma_{\mathrm c,t}$, and $Z\sim\mathcal{CN}(0,1)$ is independent of $X$ and $\Gamma^{\mathrm c}$~\cite{11391499}.

\subsection{Multi-BS State Evolution Model}\label{sec:evolution_model}
Over a time interval $\Delta$, the state transition can be modelled as~\cite{FanKalman,huSingle}
\begin{equation}
 \left\{\begin{aligned}
 \theta_t&=\theta_{t-1}+\frac{v_{t-1}\Delta}{d_{t-1}}\sin\theta_{t-1}
 +\omega_{\theta,t},\\
 d_t&=d_{t-1}-v_{t-1}\Delta\cos\theta_{t-1}+\omega_{d,t},\\
 v_t&=v_{t-1}+\omega_{v,t},\\
 a_t&=a_{t-1}\left(1+\frac{v_{t-1}\Delta}{d_{t-1}}\cos\theta_{t-1}\right)
 +\omega_{a,t}.
 \end{aligned}\right.
 \label{eq:motion}
\end{equation}
In the multi-BS scheme, $\theta_t$ is not directly measured. The monostatic and bistatic delays satisfy $c\tau_{1,t}=2r_{1,t}$ and $c\tau_{2,t}=r_{1,t}+r_{2,t}$, respectively. For $\bm b_2-\bm b_1=[D,0]^\T$ with $D>0$, the range geometry constrains the vehicle azimuth through $\cos\theta_t=(r_{1,t}^2+D^2-r_{2,t}^2)/(2Dr_{1,t})$. The extended Kalman filter (EKF) jointly estimates the azimuth and the remaining state variables from the delay and Doppler observations through the nonlinear observation model. The updated state is then propagated using~\eqref{eq:motion} to predict the beam direction. The terms $\omega_{\theta,t}$, $\omega_{d,t}$, $\omega_{v,t}$ and $\omega_{a,t}$ are the corresponding zero-mean process noises, with $\omega_{a,t}\in\mathbb C$.

For filtering, we use the equivalent real state $\bm x_t^{\mathrm r}=[\theta_t,d_t,v_t,\Re\{a_t\},\Im\{a_t\}]^\T\in\mathbb R^5$ and denote the deterministic part of~\eqref{eq:motion}, expressed in these real coordinates, by $f_\Delta^{\mathrm r}$. Let $q_a$, $q_p$ and $q_f$ denote the intensities of acceleration noise, position noise and relative channel noise, respectively. Define $\bm D_0=\diag(q_p/d^2,q_p,0,q_f|a|^2,q_f|a|^2)$, $\bm e_v=[0,0,1,0,0]^\T$ and $\bm\ell=[\sin\theta/d,-\cos\theta,0,\Re\{a\}\cos\theta/d,\Im\{a\}\cos\theta/d]^\T$. The corresponding process-noise covariance is
\begin{equation}
 \bm Q_\Delta=[\bm\ell,\bm e_v]q_a
 \begin{bmatrix}\Delta^3/3&\Delta^2/2\\\Delta^2/2&\Delta\end{bmatrix}
 [\bm\ell,\bm e_v]^\T+\Delta \bm D_0.
\label{eq:process}
\end{equation}

\endgroup
\section{Cooperative Tracking and Constellation Design}

\subsection{Sensing Observations and Cooperative Prediction}
\label{sec:cooperative_prediction}
Let $p_\ell=\Pr(X=s_\ell)$ and $\bm p=[p_1,\ldots,p_M]^\T$ denote the symbol probability mass function (PMF). Under unit average energy, the inverse second moment is
\begin{equation}
 \nu\equiv\nu_{-2}=\E[|X|^{-2}]=\sum_\ell p_\ell|s_\ell|^{-2}\ge1.
 \label{eq:moment}
\end{equation}

Each BS applies reciprocal filtering (RF) by dividing the received sample in~\eqref{eq:grid} by the known transmitted symbol, yielding $\widetilde Y_{i,t,m,k}=Y_{i,t,m,k}/X_{t,m,k}$. The filtered noise has average variance $\sigma_w^2\nu$. Each BS then processes the filtered samples using a two-dimensional FFT followed by local peak refinement to obtain the delay and Doppler estimates $\hat\tau_{i,t}$ and $\hat f_{D,i,t}$. These estimates are converted into range and range-rate observations as $\hat\rho_{i,t}=c\hat\tau_{i,t}/\chi_i$ and $\widehat{\dot\rho}_{i,t}=-\lambda\hat f_{D,i,t}/\chi_i$, respectively, where $\chi_1=2$ and $\chi_2=1$. Their noiseless counterparts are
\begin{equation}
 \begin{aligned}
 (\rho_{1,t},\dot\rho_{1,t})&=(r_{1,t},u_{1,t}),\\
 (\rho_{2,t},\dot\rho_{2,t})&=(r_{1,t}+r_{2,t},u_{1,t}+u_{2,t}).
 \end{aligned}
 \label{eq:hybrid}
\end{equation}

Define the reference sensing SNR as $\gamma_{\mathrm{s},0}=N_{\rm sc}N_{\rm sym}\zeta/\sigma_w^2$. Under the model in Section~\ref{sec:sensing_model}, the integrated echo SNR before RF is $\gamma^{\mathrm{s}}_{i,t}=\gamma_{\mathrm{s},0}|\beta_{i,t}|^2B_{N_t}(e_{\xi,t})$. The corresponding covariance of the range and range-rate estimation errors is~\cite{han2025constellationdesignofdmISACdata}
\begin{equation}
 \bm R_{i,t}=\diag\!\left(
 \frac{c^2\nu}{8\pi^2\gamma^{\mathrm{s}}_{i,t}\beta_f^2\chi_i^2},
 \frac{\lambda^2\nu}{8\pi^2\gamma^{\mathrm{s}}_{i,t}\beta_t^2\chi_i^2}\right),
 \label{eq:precision}
\end{equation}
where $\beta_f^2=N_{\rm sc}^{-1}\sum_m f_m^2$ and $\beta_t^2=N_{\rm sym}^{-1}\sum_k t_k^2$ are the second moments of the centred frequency and time grids, respectively.

In addition, normalising the complex echo-amplitude estimate at BS1 by $\sqrt{\zeta}$ yields
\begin{equation}
 \hat z_{\beta,t}=\beta_{1,t}\delta_t+\epsilon_{\beta,t},\qquad
 \epsilon_{\beta,t}\sim\mathcal{CN}(0,\nu/\gamma_{\mathrm{s},0}).
 \label{eq:amplitude_observation}
\end{equation}
Stacking the two range and range-rate observation pairs and the real and imaginary parts of $\hat z_{\beta,t}$ gives
\begin{equation}
 \bm z_t=[\hat\rho_{1,t},\widehat{\dot\rho}_{1,t},
 \hat\rho_{2,t},\widehat{\dot\rho}_{2,t},
 \Re\{\hat z_{\beta,t}\},\Im\{\hat z_{\beta,t}\}]^\T.
 \label{eq:measurement_stack}
\end{equation}
For a given transmit beam direction $\widetilde\theta_{t|t-1}$, the observation mean as a function of the state $\bm x$ is
\begin{equation}
 \begin{aligned}
 \bm h_t(\bm x,\widetilde\theta_{t|t-1})=
 [&r_1,u_1,r_1+r_2,u_1+u_2,\\
 &\Re\{\beta_1\delta\},\Im\{\beta_1\delta\}]^\T.
 \end{aligned}
 \label{eq:measurement_mean}
\end{equation}
Let $\bm h_t^{\mathrm r}$ denote the same observation function expressed in terms of the real state $\bm x^{\mathrm r}$. The real and imaginary components of $\epsilon_{\beta,t}$ each have variance $\nu/(2\gamma_{\mathrm{s},0})$. With independent noise at the two BSs, the measurement covariance is
\begin{equation}
 \bm R_t=\operatorname{blkdiag}\left(\bm R_{1,t},\bm R_{2,t},
 \frac{\nu}{2\gamma_{\mathrm{s},0}}\bm I_2\right).
 \label{eq:measurement_covariance}
\end{equation}

The observation model is $\bm z_t=\bm h_t^{\mathrm r}(\bm x_t^{\mathrm r},\widetilde\theta_{t|t-1})+\bm\eta_t$, where $\bm\eta_t\sim\mathcal N(\bm0,\bm R_t)$ denotes the measurement noise with covariance $\bm R_t\in\mathbb R^{6\times6}$. From~\eqref{eq:hybrid}, the Jacobian of the two range observations with respect to the planar vehicle position is
\begin{equation}
 \bm H_r=\begin{bmatrix}\bm g_1^\T\\(\bm g_1+\bm g_2)^\T\end{bmatrix},\qquad
 \det \bm H_r=\det[\bm g_1,\bm g_2].
 \label{eq:range_geometry}
\end{equation}
When the two line-of-sight directions are nonparallel, $\bm H_r$ is nonsingular, enabling local estimation of the vehicle position and azimuth from the two range observations without direct angle measurements.

 For $h\in\{1,2\}$, let $f_t^{(h)}$ denote the real-state transition from $t-h$ to $t$, with Jacobian $\bm F_t^{(h)}$ and accumulated process-noise covariance $\bm Q_t^{(h)}$ computed from~\eqref{eq:process}. The EKF prediction from the posterior state estimate $\hat{\bm x}^{\mathrm r}_{t-h|t-h}$ and covariance $\bm P_{t-h|t-h}$ is
\begin{equation}
 \begin{aligned}
 \widetilde{\bm x}^{\mathrm r}_{t|t-h}&=f_t^{(h)}(\hat{\bm x}^{\mathrm r}_{t-h|t-h}),\\
 \bm P_{t|t-h}&=\bm F_t^{(h)}\bm P_{t-h|t-h}(\bm F_t^{(h)})^\T+\bm Q_t^{(h)}.
 \end{aligned}
 \label{eq:beam_prediction}
\end{equation}
At time $t$, BS1 uses the state estimate at $t-1$ to form the transmit-beam prediction $\widetilde\theta_{t|t-1}$ ($h=1$). The UE uses the receive-beam prediction $\widetilde\theta_{t|t-2}$ ($h=2$), which is based on the state estimate at $t-2$ and conveyed in the preceding frame.

At each sensing update, the observation Jacobian $\bm H_t=\partial\bm h_t^{\mathrm r}/\partial\bm x^{\mathrm r}$ is evaluated at the predicted state $\widetilde{\bm x}^{\mathrm r}_{t|t-1}$, with the transmit beam direction held fixed. The EKF then computes the posterior covariance, Kalman gain $\bm K_t$ and posterior state estimate as
\begin{equation}
 \begin{aligned}
 \bm P_{t|t}&=[\bm P_{t|t-1}^{-1}+\bm H_t^\T\bm R_t^{-1}\bm H_t]^{-1},\\
 \bm K_t&=\bm P_{t|t}\bm H_t^\T\bm R_t^{-1},\\
 \hat{\bm x}^{\mathrm r}_{t|t}&=\widetilde{\bm x}^{\mathrm r}_{t|t-1}+\bm K_t[\bm z_t-\bm h_t^{\mathrm r}(\widetilde{\bm x}^{\mathrm r}_{t|t-1},\widetilde\theta_{t|t-1})].
 \end{aligned}
 \label{eq:filter}
\end{equation}

\subsection{Constellation-Dependent Prediction Error}
\label{sec:tracking_metrics}

Under a local zero-mean Gaussian state-error approximation, linearising $\xi=\cos\theta$ at $\widetilde\theta_{t|t-1}$ gives $e_{\xi,t}\sim\mathcal N(0,s_t)$, where $s_t=s_t(\nu)=\bm J_{\xi,t}\bm P_{t|t-1}(\nu)\bm J_{\xi,t}^\T$ and $\bm J_{\xi,t}=[-\sin\widetilde\theta_{t|t-1},0,0,0,0]$. Averaging the transmit power gain in~\eqref{eq:beam_gain} gives
\begin{equation}
 \bar B_{N_t}(s_t)=\frac1{N_t}+\frac2{N_t^2}\sum_{j=1}^{N_t-1}(N_t-j)
 e^{-\pi^2j^2s_t/2}.
 \label{eq:mean_gain}
\end{equation}
Let $d_{tj}(\bm x^{\mathrm r})>0$, $j=1,\ldots,6$, denote the diagonal entries of~\eqref{eq:measurement_covariance} evaluated at state $\bm x^{\mathrm r}$ with $\nu=1$ and unit transmit gain. We evaluate these coefficients at the predicted state and replace $B_{N_t}(e_{\xi,t})$ in~\eqref{eq:precision} with $\bar B_{N_t}(s_t)$ to obtain the covariance approximation

\begin{equation}
 \begin{aligned}
 \bm R_t(\nu)&\simeq\nu\bm D_t\!\left(\widetilde{\bm x}^{\mathrm r}_{t|t-1}(\nu),s_t(\nu)\right),\\
 \bm D_t(\bm x^{\mathrm r},s)&=\diag\!\left(\frac{d_{t1}(\bm x^{\mathrm r})}{\bar B_{N_t}(s)},\ldots,
 \frac{d_{t4}(\bm x^{\mathrm r})}{\bar B_{N_t}(s)},\right.\\
 &\hspace{12mm}\left.d_{t5}(\bm x^{\mathrm r}),d_{t6}(\bm x^{\mathrm r})\right).
 \end{aligned}
 \label{eq:moment_R}
\end{equation}

Since $\bar B_{N_t}'(s)\le0$, $\partial\bm D_t(\bm x^{\mathrm r},s)/\partial s\succeq0$.  The symbol PMF affects the measurement covariance through its inverse second moment $\nu$. The EKF update and prediction in~\eqref{eq:filter} and~\eqref{eq:beam_prediction} yield the state prediction error covariance $\bm P_{t|t-1}(\nu)$. The corresponding beam prediction RMSE is

\begin{equation}
 \widetilde R_\theta(\nu)=\frac{180}{\pi}\sqrt{[\bm P_{t|t-1}(\nu)]_{11}}.
 \label{eq:moment_beam}
\end{equation}

\subsection{PCS for Vehicle Communication}
PCS optimises $\bm p$ while keeping the constellation coordinates fixed.
For a fixed trajectory and linearisation, with a common initial covariance, $\partial\bm D_t/\partial s\succeq0$ implies that the covariance recursions in~\eqref{eq:beam_prediction} and~\eqref{eq:filter} preserve ordering as $\nu$ increases. Hence, minimising $\nu$ minimises the local beam prediction RMSE. The PMF constraints are
\begin{equation}
 p_\ell\ge0,\qquad \sum_\ell p_\ell=1,\qquad
 \sum_\ell p_\ell|s_\ell|^2=1.
 \label{eq:pmf}
\end{equation}
Therefore, the minimum inverse second moment is obtained by
\begin{equation}
 \nu_\star=\min_{\bm p\ \text{satisfying}\ \eqref{eq:pmf}}
 \sum_\ell\frac{p_\ell}{|s_\ell|^2}.
 \label{eq:moment_lp}
\end{equation}
For the considered constellations, let $E_-<1<E_+$ denote the nearest available symbol energies below and above unity, respectively. A PMF minimising $\nu$ is supported on symbols at these two energy levels, with total probability masses $q_-$ and $q_+$ given by
\begin{equation}
 q_-=\frac{E_+-1}{E_+-E_-},\quad q_+=1-q_-,\quad
 \nu_\star=\frac{E_-+E_+-1}{E_-E_+}.
 \label{eq:shell_solution}
\end{equation}

For the system's end goal of communication, we maximise the MI over the symbol PMF at each prescribed $\nu$ and then optimise over $\nu$. Let $\Gamma^{\mathrm c}_\nu$ denote the SNR in~\eqref{eq:communication_snr}, and let $f_\ell(y,\gamma)=\pi^{-1}\exp(-|y-\sqrt\gamma s_\ell|^2)$ denote the output density conditioned on $X=s_\ell$ and SNR $\gamma$. For independent transmitted symbols, the conditional MI $\mathcal I(\bm p,\nu)=I(X;Y\mid\Gamma^{\mathrm c}_\nu)$ is
\begin{equation}
 \begin{aligned}
 \mathcal I(\bm p,\nu)
 &=\E_{\Gamma^{\mathrm{c}}_\nu}\!\left[\sum_{\ell:p_\ell>0}p_\ell\int_{\mathbb C}
 f_\ell(y,\Gamma^{\mathrm{c}}_\nu)\right.\\[-1mm]
 &\qquad\left.{}\times\log_2\!\frac{f_\ell(y,\Gamma^{\mathrm{c}}_\nu)}{\sum_j p_j f_j(y,\Gamma^{\mathrm{c}}_\nu)}\,d^2y\right].
 \end{aligned}
 \label{eq:cooperative_mi}
\end{equation}
Let $\mathcal P_{\rm sym}$ denote the set of PMFs assigning equal probabilities to symbols related by $\pi/2$ rotations or complex conjugation. For a prescribed $\nu$, the communication-oriented PCS problem is
\begin{equation}
 \begin{aligned}
 R_{\mathcal S}^*(\nu)&=\max_{\bm p\in\mathcal P_{\rm sym}}\mathcal I(\bm p,\nu),\\
 \text{s.t.}\quad &\bm p\ge0,\quad \bm 1^\T\bm p=1,\\
 &\sum_\ell p_\ell|s_\ell|^2=1,\quad
 \sum_\ell p_\ell|s_\ell|^{-2}=\nu.
 \end{aligned}
 \label{eq:mi_pcs}
\end{equation}
Under the Gaussian observation model in Section~\ref{sec:cooperative_prediction}, the SNR distribution depends on $\bm p$ only through $\nu$. Hence, for fixed $\nu$,~\eqref{eq:cooperative_mi} is concave in $\bm p$.

\section{Numerical Results}
\label{sec:numerical_results}

\subsection{Simulation Setup}
\label{sec:simulation_setup}
We compare cooperative and single-BS architectures, where both share identical transmit energy, waveform, and motion parameters, with $N_t = N_u = 32$ and a vehicle moving at a constant velocity of $15$ m/s along a parallel road. Cooperative tracking additionally utilises $N_r$ receive elements at passive BS2. The OFDM waveform operates at $f_c = 28$ GHz with $N_{\rm sc} = 1024$ subcarriers, $\Delta f = 100$ kHz subcarrier spacing, $N_{\rm sym} = 512$ symbols, and symbol duration $T_s = 11\,\mu$s, yielding a bandwidth of $102.4$ MHz. Both the sensing and aligned communication reference SNRs are fixed at $20$ dB.

\subsection{Dynamic Beam Alignment}
\label{sec:dynamic_beam_alignment}

\begin{figure}[t]
\centering
\includegraphics[width=0.9\columnwidth]{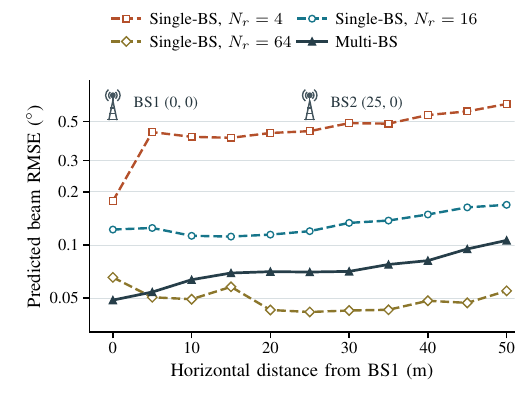}
\caption{Predicted beam RMSE versus horizontal distance from BS1 with
uniform 64-QAM and a fixed 20-dB receive SNR.}
\label{fig:dynamic_beam_alignment}
\end{figure}

To isolate the effects of receive aperture and trajectory geometry before introducing constellation shaping, a uniform 64-QAM baseline is used with BS1 at $(0,0)$ m and BS2 at $(25,0)$ m. Each nominal terminal position $x \in \{0, 5, \ldots, 50\}$ m is evaluated over independent $0.5$-s tracking runs for $N_r \in \{4, 16, 64\}$. Under this simulation setup, as shown in Fig.~\ref{fig:dynamic_beam_alignment}, increasing the receive aperture $N_r$ substantially lowers the single-BS predicted beam RMSE at $x = 25$ m from $0.441^\circ$ ($N_r = 4$) to $0.120^\circ$ ($N_r = 16$) and $0.042^\circ$ ($N_r = 64$) by refining (Multiple Signal Classification) MUSIC-based angular estimation. By contrast, the cooperative multi-BS scheme achieves an RMSE of $0.070^\circ$ at $x = 25$ m using monostatic and bistatic range-Doppler observations without direct angular estimation. At a fixed post-combining SNR, receive-array gain is normalised out of the scalar range-Doppler channels; therefore, a single multi-BS curve (evaluated at $N_r = 16$) is plotted as a reference. The cooperative scheme outperforms the single-BS baselines with 4 and 16 receive elements at all tested terminal positions. The single-BS baseline with 64 receive elements achieves a lower RMSE at the tested positions from \(x=5\) m to \(x=50\) m.  

Beyond array size, trajectory geometry strongly governs prediction accuracy. The single-BS baselines with 4 and 16 receive elements show an overall increase in RMSE as the nominal terminal horizontal coordinate increases. Similarly, the multi-BS RMSE rises from $0.049^\circ$ at $x = 0$ m to $0.106^\circ$ at $x = 50$ m, exhibiting a steeper degradation past BS2 ($x > 30$ m). This behaviour is consistent with the geometric observability condition in~\eqref{eq:range_geometry}: as the terminal position lies farther beyond BS2, the line-of-sight unit vectors $\bm g_1$ and $\bm g_2$ become increasingly collinear, diminishing spatial geometric diversity. Because the received SNR is held constant across the evaluated positions, these trends reflect the combined impact of sensing geometry and kinematic error propagation.

\begin{table}[t]
\centering
\caption{Processing time per $0.5$-s tracking run (s, mean $\pm$ standard deviation).}
\label{tab:processing_latency}
\begin{tabular}{ccc}
\hline
$N_r$ per BS & Single-BS & \textbf{Multi-BS} \\
\hline
4  & $1.45\pm0.03$ & \textbf{$1.30\pm0.04$ }\\
16 & $2.35\pm0.04$ & \textbf{$1.95\pm0.03$} \\
64 & $6.08\pm0.16$ & \textbf{$4.80\pm0.19$} \\
\hline
\end{tabular}
\par\smallskip
\end{table}
In addition to tracking accuracy, Table~\ref{tab:processing_latency} compares the mean processing time per $0.5$-s tracking run. For both architectures, the runtime grows substantially with the per-BS receive array size $N_r$ due to higher-dimensional spatial processing; however, the proposed multi-BS scheme consistently achieves lower latency than the single-BS baseline, reducing the runtime from $1.45$~s to $1.30$~s at $N_r = 4$, from $2.35$~s to $1.95$~s at $N_r = 16$, and from $6.08$~s to $4.80$~s at $N_r = 64$ (a $21.1\%$ reduction). This latency advantage combines the avoidance of MUSIC-based angular spectrum searches with parallel range-Doppler processing at the two BSs. Combined with the accuracy results in Fig.~\ref{fig:dynamic_beam_alignment}, the multi-BS framework with $N_r = 16$ achieves an RMSE of $0.070^\circ$ in $1.95$~s, outperforming the $16$-antenna single-BS baseline in both accuracy and speed while requiring less than one-third of the processing time of the $64$-antenna single-BS configuration ($6.08$~s).

\subsection{Communication Performance of Different Constellations}
\label{sec:constellation_communication_results}

\begin{figure}[t]
\centering
\resizebox{0.8\columnwidth}{!}{%
\begin{tikzpicture}\begin{axis}[letteraxis,ymode=normal,width=3.00in,height=1.95in,xlabel={Inverse second moment $\nu_{-2}$ of data constellation},ylabel={Beam prediction RMSE ($^\circ$)},xmin=1,xmax=6,xtick={1,2,3,4,5,6},ymin=0.020,ymax=0.071,ytick={.02,.03,.04,.05,.06,.07},scaled y ticks=false,yticklabel style={/pgf/number format/fixed,/pgf/number format/precision=2},legend style={at={(.995,.005)},anchor=south east}]
\addplot[qam,dashed,thick] coordinates {(1,0.0361590268112) (1.25,0.0387453591104) (1.5,0.0410448861519) (1.75,0.0431321007379) (2,0.0450544112109) (2.25,0.0468440901668) (2.5,0.0485242279516) (2.75,0.0501119914581) (3,0.0516205391456) (3.25,0.0530602108317) (3.5,0.0544393008647) (3.75,0.0557645794821) (4,0.0570416552255) (4.25,0.0582752319496) (4.5,0.0594692478547) (4.75,0.0606270392859) (5,0.0617521908706) (5.25,0.0628465869343) (5.5,0.0639127019642) (5.75,0.0649525485224) (6,0.0659679059357)};
\addlegendentry{Monte Carlo single BS}
\addplot[black,solid] coordinates {(1,0.0323016592489) (1.05,0.0327252781833) (1.1,0.0331368952473) (1.15,0.0335374138386) (1.2,0.0339276338846) (1.25,0.0343082674009) (1.3,0.0346799511969) (1.35,0.0350432573381) (1.4,0.0353987018287) (1.45,0.0357467518673) (1.5,0.0360878319522) (1.55,0.0364223290483) (1.6,0.0367505969863) (1.65,0.0370729602269) (1.7,0.0373897170992) (1.75,0.0377011425986) (1.8,0.0380074908152) (1.85,0.0383089970503) (1.9,0.0386058796681) (1.95,0.0388983417219) (2,0.0391865723869) (2.05,0.0394707482271) (2.1,0.0397510343187) (2.15,0.0400275852501) (2.2,0.0403005460129) (2.25,0.0405700528001) (2.3,0.0408362337207) (2.35,0.0410992094431) (2.4,0.0413590937742) (2.45,0.041615994183) (2.5,0.0418700122741) (2.55,0.0421212442173) (2.6,0.0423697811379) (2.65,0.0426157094723) (2.7,0.0428591112922) (2.75,0.0431000646006) (2.8,0.0433386436034) (2.85,0.043574918958) (2.9,0.0438089580013) (2.95,0.0440408249599) (3,0.0442705811437) (3.05,0.0444982851238) (3.1,0.0447239928977) (3.15,0.0449477580413) (3.2,0.0451696318504) (3.25,0.045389663471) (3.3,0.0456079000211) (3.35,0.0458243867037) (3.4,0.0460391669111) (3.45,0.0462522823233) (3.5,0.0464637729991) (3.55,0.046673677461) (3.6,0.0468820327748) (3.65,0.0470888746239) (3.7,0.047294237379) (3.75,0.0474981541634) (3.8,0.0477006569137) (3.85,0.0479017764379) (3.9,0.0481015424687) (3.95,0.0482999837145) (4,0.048497127907) (4.05,0.0486930018463) (4.1,0.0488876314427) (4.15,0.0490810417575) (4.2,0.0492732570396) (4.25,0.0494643007621) (4.3,0.0496541956552) (4.35,0.0498429637382) (4.4,0.0500306263498) (4.45,0.0502172041762) (4.5,0.0504027172786) (4.55,0.0505871851182) (4.6,0.050770626581) (4.65,0.0509530600006) (4.7,0.0511345031799) (4.75,0.0513149734124) (4.8,0.0514944875015) (4.85,0.0516730617797) (4.9,0.0518507121262) (4.95,0.052027453984) (5,0.0522033023763) (5.05,0.0523782719219) (5.1,0.05255237685) (5.15,0.0527256310142) (5.2,0.0528980479061) (5.25,0.053069640668) (5.3,0.0532404221053) (5.35,0.0534104046983) (5.4,0.053579600613) (5.45,0.0537480217124) (5.5,0.0539156795664) (5.55,0.0540825854619) (5.6,0.0542487504118) (5.65,0.0544141851647) (5.7,0.0545789002127) (5.75,0.0547429058006) (5.8,0.0549062119331) (5.85,0.0550688283829) (5.9,0.055230764698) (5.95,0.0553920302084) (6,0.0555526340333)};
\addlegendentry{Theoretical double BS (Eq.~26)}
\addplot[apsk,only marks,mark=o,mark options={fill=white}] coordinates {(1,0.0325933524408) (1.25,0.0346039183584) (1.5,0.0363836265657) (1.75,0.0379950592696) (2,0.0394775778414) (2.25,0.0408576896966) (2.5,0.0421541702797) (2.75,0.0433808458221) (3,0.0445482176274) (3.25,0.0456644650488) (3.5,0.0467360935953) (3.75,0.0477683697193) (4,0.0487656218185) (4.25,0.0497314542767) (4.5,0.0506689032233) (4.75,0.0515805521839) (5,0.052468619481) (5.25,0.0533350253281) (5.5,0.0541814440595) (5.75,0.0550093453005) (6,0.0558200267909)};
\addlegendentry{Monte Carlo double BS}
\end{axis}\end{tikzpicture}%
}
\caption{Beam prediction RMSE versus $\nu_{-2}$ at a 20-dB sensing reference SNR.}
\label{fig:primary}
\end{figure}
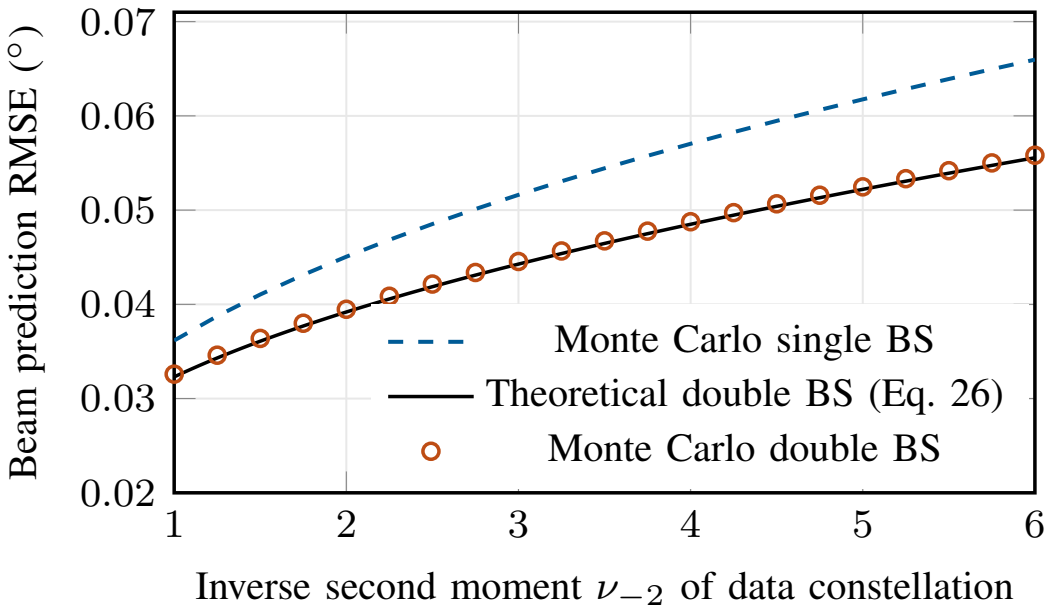

 We compare PCS based on square $64$-QAM and $64$-APSK to evaluate the effect of constellation codebook on the achievable MI, motivated by prior works~\cite{xie2014polar, geiger2026constellation}. For each prescribed inverse second moment $\nu$, the symbol PMFs are optimised under the same average-power constraint. The BS positions and vehicle motion follow the settings in the preceding subsection. Figure~\ref{fig:primary} shows that cooperative tracking achieves lower transmit-beam RMSE than the single-BS reference, with curves showing negligible difference between theory~\eqref{eq:moment_beam} and Monte Carlo results. RMSE increases with $\nu$, consistent with the measurement covariance in~\eqref{eq:moment_R}. The resulting prediction errors affect the communication SNR through both transmit and receive beamforming gains.

\begin{figure}[t]
\centering
\makebox[\columnwidth][c]{\includegraphics[scale=0.8]{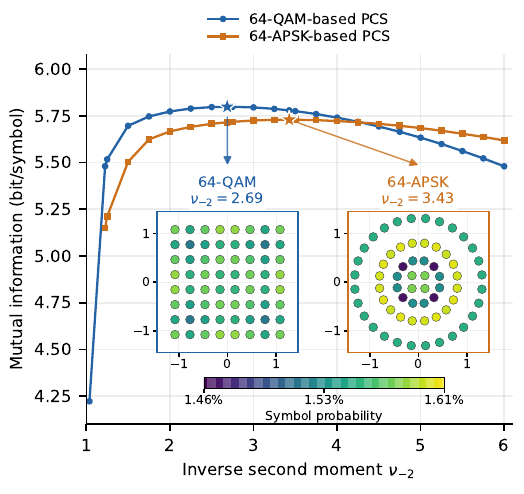}}
\caption{Optimised conditional MI~\eqref{eq:mi_pcs} versus $\nu_{-2}$ with 20-dB sensing and aligned communication references. Stars mark the highest sampled MI. The corresponding QAM- and APSK-based PCS distributions appear in the insets, with a shared symbol-probability colour scale.}
\label{fig:mi}
\end{figure}

Figure~\ref{fig:mi} compares the optimised conditional MI of the two codebooks. While the beam prediction observes a strictly increasing RMSE in fig 3 with increasing $\nu_{-2}$, the bottom-line communication performance observes a peak. Increasing $\nu_{-2}$ yields a multi-level constellation with more uniform constellation probabilities which first increases the MI, but further increase would hamper the beam tracking performance and harm the MI. Over the evaluated range, $64$-QAM-based PCS achieves higher MI for $\nu_{-2}\leq4.25$, whereas $64$-APSK-based PCS achieves higher MI for $\nu_{-2}>4.25$. The codebooks attain their peak MI at different inverse second moments, with $64$-QAM-based PCS achieving the higher peak of approximately $5.80$ bit/symbol at $\nu_{-2}=2.69$. Thus, the codebook with the highest peak MI need not provide the highest MI at every prescribed inverse second moment. Under the adopted Gaussian observation model, the two codebooks yield the same tracking-dependent SNR distribution at a common $\nu$. Their MI difference therefore arises from the constellation geometry and the optimised symbol PMF. The crossover of the two curves shows that codebook selection must account for the prescribed inverse second moment, even when the modelled tracking performance is the same.

\section{Conclusion}

This letter proposes cooperative vehicle beam tracking with PCS using monostatic and bistatic range--Doppler observations, enabling transmit and receive beam prediction without direct angular measurements. Under the adopted covariance model, we relate the inverse second moment to beam prediction error and derive a closed-form tracking-optimal PCS design. We further optimise conditional MI by accounting for the symbol PMF and prediction-dependent beamforming gains. Numerical results show improved prediction accuracy over the single-BS baselines with $4$ and $16$ receive elements, together with lower estimated processing latency under parallel BS processing. Furthermore, the conditional MI comparison between QAM- and APSK-based PCS shows that $64$-QAM-based PCS achieves the higher peak MI and that the preferred codebook depends on the prescribed inverse second moment.

\end{document}